\documentclass[preprint,prd,aps,showpacs,showkeys,nofootinbib]{revtex4}
\usepackage{amsmath,amssymb}
\usepackage{graphicx}
\usepackage{float}
\usepackage{placeins}
\usepackage{needspace}
\usepackage{bm}
\usepackage{url}
\usepackage{hyperref}
\hypersetup{hidelinks}


\ifdefined\CompactPreview
  \let\FullQualityIncludegraphics\includegraphics
  \renewcommand{\includegraphics}[2][]{%
    \IfFileExists{preview-figures/#2}{%
      \FullQualityIncludegraphics[#1]{preview-figures/#2}%
    }{%
      \FullQualityIncludegraphics[#1]{#2}%
    }%
  }
\fi

\makeatletter
\AtBeginDocument{%
  \def\frontmatter@affiliationfont{\small\itshape\linespread{1.05}\selectfont}%
}
\makeatother

\begin{document}
\title{Neutral fermion dark matter in the extension of LRSM with three fermion triplets}
\author{Wen Lu$^{1,2,3}$, Wen-Hui Zhang$^{1,2,3}$, Ao Sun$^{1,2,3}$, Zhong-Jun Yang$^{1,2,3,4}$\footnote{zj\_yang@lit.edu.cn},\\
Shu-Min Zhao$^{1,2,3}$\footnote{zhaosm@hbu.edu.cn},
Tai-Fu Feng$^{1,2,3,5}$\footnote{fengtf@hbu.edu.cn},
Xing-Xing Dong$^{1,2,3}$\footnote{dongxx@hbu.edu.cn}}
\affiliation{
$^1$ College of Physics Science and Technology, Hebei University, Baoding, 071002, China\\
$^2$ Hebei Key Laboratory of High-precision Computation and Application of Quantum Field Theory, Baoding, 071002, China\\
$^3$ Hebei Research Center of the Basic Discipline for Computational Physics, Baoding, 071002, China\\
$^4$ Department of Mathematics and Physics, Luoyang Institute of Science and Technology, Luoyang 471023, China\\
$^5$ Department of Physics, Chongqing University, Chongqing 401331, China}
\begin{abstract}
To identify a viable dark matter candidate, we study an extension of the left-right symmetric model (LRSM) with three \(SU(2)_R\) triplet Weyl fermions. In this model, the lightest neutral mass eigenstate formed from these fermions can serve as a cold dark matter candidate. For this dark matter candidate, the relic abundance and direct detection constraints can both be satisfied in some viable parameter spaces. At the same time, the model can accommodate not only the observed Higgs boson near \(125\) GeV but also an additional scalar state near \(95\) GeV that can account for the diphoton excesses reported by CMS and ATLAS, together with the LEP excess in the \(Zb\bar b\) channel at a similar mass.

\end{abstract}

\maketitle

\section{Introduction}

Dark matter has strong observational support from galaxy rotation curves \cite{corbelli2000}, gravitational lensing \cite{taylor1998}, studies of structure formation \cite{springel2005}, and measurements of cosmic microwave background anisotropies \cite{spergel2003}. These observations also provide important clues to the properties of dark matter. Observations of the cosmic microwave background and structure formation constrain the electromagnetic interactions of dark matter, favoring electrically neutral candidates \cite{dvorkin2014}. Within the standard \(\Lambda\)CDM cosmological model, measurements of the cosmic microwave background anisotropies by the Planck satellite give the dark matter relic abundance as \(\Omega_{\rm DM}h^2=0.1200\pm0.0012\) at the \(68\%\) confidence level \cite{planck2018}. A particle accounting for this abundance must be sufficiently long-lived to survive from the early Universe to the present day. In addition, direct detection experiments, including LUX-ZEPLIN (LZ) \cite{lz2024}, XENONnT \cite{xenonnt2024}, and PandaX-4T \cite{pandax2025}, set the upper limits on dark matter scattering cross sections with nucleons. Although these results place various constraints on the properties of dark matter, its particle identity is still unknown. Identifying such a particle remains one of the central problems in particle physics.

It is natural to first search for such a particle in the Standard Model (SM) because of its success. However, the SM cannot provide a viable dark matter candidate to account for the observed relic abundance. To address this limitation, various extensions of the SM have been proposed. Among them, the left-right symmetric model (LRSM), based on the gauge group \(SU(3)_C\times SU(2)_L\times SU(2)_R\times U(1)_{B-L}\), has attracted considerable attention \cite{pati1974,mohapatra1975,senjanovic1975}. In the minimal LRSM, a neutral CP-even scalar \(\Delta^0\) has been studied as a cold dark matter candidate~\cite{dev2025scalar}. The scalar candidate \(\Delta^0\) originates from the Higgs sector of the LRSM, which contains a scalar bidoublet \(\Phi\) and a right-handed scalar triplet \(\Delta_R\). The observed Higgs boson near \(125\) GeV arises predominantly from the neutral CP-even components of \(\Phi\). The neutral component of \(\Delta_R\) acquires a nonzero vacuum expectation value (VEV) \(v_R\), breaking \(SU(2)_R\times U(1)_{B-L}\) to the SM hypercharge group \(U(1)_Y\), and the CP-even fluctuation about this VEV forms the dominant component of \(\Delta^0\). Through mixing with the neutral CP-even components of the bidoublet \(\Phi\), \(\Delta^0\) can account for the excesses reported near \(95\) GeV \cite{dev2024}. However, the mixing required to explain these excesses induces decays of \(\Delta^0\) into SM particles at rates too large for its lifetime to satisfy the longevity requirement for a viable dark matter candidate.

To accommodate a dark matter candidate while allowing \(\Delta^0\) to account for the excesses near \(95\) GeV, we consider an extension of the LRSM with three \(SU(2)_R\) triplet Weyl fermions \cite{berlin2016}. The neutral components of these triplets mix to form three Majorana mass eigenstates, with the lightest state \(\chi_1^0\) serving as the dark matter candidate. In the early Universe, \(\chi_1^0\) is initially in thermal equilibrium with the surrounding plasma. As the Universe expands and cools, its annihilation rate falls below the expansion rate, causing \(\chi_1^0\) to freeze out while nonrelativistic and leave a relic abundance \cite{scherrer1986}. As a thermal weakly interacting massive particle (WIMP) candidate, \(\chi_1^0\) has a relic abundance determined by its annihilation processes and possible coannihilation with nearly degenerate fermions \cite{arcadi2018,griest1991}. Resonant enhancement of these annihilation and coannihilation processes through exchange of the right-handed charged gauge boson \(W_R\) and the heavy neutral gauge boson \(Z'\) may reduce the relic abundance of \(\chi_1^0\) to the observed value. This enhancement occurs when the combined mass of the annihilating or coannihilating fermions is close to the mass of the exchanged gauge boson. Since the masses of \(W_R\) and \(Z'\) depend on the VEV \(v_R\), varying this value shifts the resonance regions and changes the parameter space compatible with the observed relic abundance. The same VEV \(v_R\) also enters the CP-even scalar mass matrix and affects the masses and mixing of the states near \(95\) and \(125\) GeV. The scalar mixing affects the couplings of these states to SM particles and hence their observable signal strengths. This shared dependence on \(v_R\) motivates a joint study of dark matter phenomenology and the \(95\) GeV excesses, taking into account the measured properties of the \(125\) GeV Higgs boson.

The excesses near \(95\) GeV have been reported in searches in the \(\gamma\gamma\) channel at the LHC and the \(b\bar b\) channel at LEP. At \(95.4\) GeV, the ATLAS and CMS Run 2 diphoton searches reported local excesses of \(1.7\sigma\) \cite{atlas95} and \(2.9\sigma\) \cite{cms95}, respectively. Neglecting possible correlations between the two results, their combined local significance is approximately \(3.1\sigma\) \cite{biekotter2024}. Earlier searches at LEP also reported a \(2.3\sigma\) local excess in the \(e^+e^-\to Zb\bar b\) channel in the mass region near \(95\) GeV \cite{lep2003}. These \(\gamma\gamma\) and \(b\bar b\) excesses may be simultaneously explained by the scalar \(\Delta^0\) introduced above \cite{dev2024}. We examine whether this interpretation can be realized in parameter regions that also satisfy constraints from the dark matter relic abundance, direct detection, and measurements of the \(125\) GeV Higgs boson.

The paper is organized as follows. Section II presents the field content, mass matrices, and relevant interactions of the model. Section III describes the theoretical calculations of the relic abundance, dark matter scattering cross sections with nucleons, and Higgs signal strengths. Section IV discusses the numerical results. We summarize our conclusions in Section V.

\section{The Model}

In this section, we briefly describe the basic features of the extended LRSM. The model is based on the gauge group \(SU(3)_C\times SU(2)_L\times SU(2)_R\times U(1)_{B-L}\), with the quantum numbers of the fermion and scalar fields listed in Table~\ref{tab:fields} \cite{pati1974,mohapatra1975,senjanovic1975,berlin2016}. The left-handed scalar triplet \(\Delta_L(1,3,1,1)\) is assumed to be heavy at the D-parity breaking scale and is therefore omitted from the low-energy theory \cite{chang1984}.

\begin{table}[htbp]
\centering
\caption{Gauge quantum numbers of the fermion and scalar fields in the extended LRSM under the gauge group \(SU(3)_C\times SU(2)_L\times SU(2)_R\times U(1)_{B-L}\).}
\begin{tabular}{|c|c|c|c|c|}
\hline
Field & \(SU(3)_C\) & \(SU(2)_L\) & \(SU(2)_R\) & \(U(1)_{B-L}\) \\
\hline
\(Q_L\) & 3 & 2 & 1 & \(1/6\) \\
\hline
\(Q_R\) & 3 & 1 & 2 & \(1/6\) \\
\hline
\(L_L\) & 1 & 2 & 1 & \(-1/2\) \\
\hline
\(L_R\) & 1 & 1 & 2 & \(-1/2\) \\
\hline
\(\Phi\) & 1 & 2 & 2 & 0 \\
\hline
\(\Delta_R\) & 1 & 1 & 3 & 1 \\
\hline
\(T_1\) & 1 & 1 & 3 & 0 \\
\hline
\(T_2\) & 1 & 1 & 3 & 1 \\
\hline
\(T_3\) & 1 & 1 & 3 & \(-1\) \\
\hline
\end{tabular}
\label{tab:fields}
\end{table}

\subsection{Higgs sector}
\label{sec:scalar-sector}

The Higgs sector contains a scalar bidoublet \(\Phi\) and a right-handed scalar triplet \(\Delta_R\)~\cite{dev2016}, which are written as
\begin{eqnarray}
&&\Phi=\begin{pmatrix}H_1^0&H_2^+\\H_1^-&H_2^0\end{pmatrix},\qquad
\Delta_R=\begin{pmatrix}\Delta_R^+/\sqrt{2}&\Delta_R^{++}\\\Delta_R^0&-\Delta_R^+/\sqrt{2}\end{pmatrix}.
\end{eqnarray}
The neutral scalar fields are expanded around their VEVs as
\begin{eqnarray}
&&H_1^0=\frac{1}{\sqrt{2}}\phi_{H10}+\frac{1}{\sqrt{2}}v_1+\frac{i}{\sqrt{2}}\sigma_{H10},\nonumber\\
&&H_2^0=\frac{1}{\sqrt{2}}\phi_{H20}+\frac{1}{\sqrt{2}}v_2+\frac{i}{\sqrt{2}}\sigma_{H20},\nonumber\\
&&\Delta_R^0=\frac{1}{\sqrt{2}}\phi_{R0}+\frac{1}{\sqrt{2}}v_R+\frac{i}{\sqrt{2}}\sigma_{R0},
\label{eq:vev-convention}
\end{eqnarray}
where \(v=\sqrt{v_1^2+v_2^2}\simeq246\) GeV is the electroweak symmetry-breaking scale. The neutral triplet component has the VEV \(\langle\Delta_R^0\rangle=v_R/\sqrt2\), which sets the right-handed symmetry-breaking scale. Motivated by the hierarchy between the top and bottom quark masses, we assume \(\tan\beta\equiv v_2/v_1\ll1\) \cite{zhang2008fcnc}, which simplifies the subsequent discussion.

The CP-conserving scalar potential is
\begin{equation}
\begin{aligned}[b]
V={}&-\mu_1^2\operatorname{Tr}(\Phi^\dagger\Phi)
+\mu_2^2\big[\operatorname{Tr}(\Phi^\dagger\widetilde\Phi)
+\operatorname{Tr}(\widetilde\Phi^\dagger\Phi)\big]
-\mu_3^2\operatorname{Tr}(\Delta_R^\dagger\Delta_R)\\
&+\lambda_1\big[\operatorname{Tr}(\Phi^\dagger\Phi)\big]^2
+\lambda_2\Big\{\big[\operatorname{Tr}(\Phi^\dagger\widetilde\Phi)\big]^2
+\big[\operatorname{Tr}(\widetilde\Phi^\dagger\Phi)\big]^2\Big\}\\
&+\lambda_3\operatorname{Tr}(\Phi^\dagger\widetilde\Phi)
\operatorname{Tr}(\widetilde\Phi^\dagger\Phi)
-\lambda_4\operatorname{Tr}(\Phi^\dagger\Phi)
\big[\operatorname{Tr}(\Phi^\dagger\widetilde\Phi)
+\operatorname{Tr}(\widetilde\Phi^\dagger\Phi)\big]\\
&+\rho_1\big[\operatorname{Tr}(\Delta_R^\dagger\Delta_R)\big]^2
+\rho_2\operatorname{Tr}(\Delta_R\Delta_R)
\operatorname{Tr}(\Delta_R^\dagger\Delta_R^\dagger)
+\alpha_1\operatorname{Tr}(\Phi^\dagger\Phi)
\operatorname{Tr}(\Delta_R^\dagger\Delta_R)\\
&-\alpha_2\big[\operatorname{Tr}(\Phi^\dagger\widetilde\Phi)
+\operatorname{Tr}(\widetilde\Phi^\dagger\Phi)\big]
\operatorname{Tr}(\Delta_R^\dagger\Delta_R)
+\alpha_3\operatorname{Tr}(\Phi^\dagger\Phi\Delta_R\Delta_R^\dagger),
\end{aligned}
\label{eq:scalar-potential}
\end{equation}
where \(\widetilde\Phi=\sigma_2\Phi^*\sigma_2\), with \(\sigma_2\) being the second Pauli matrix. The mass parameters \(\mu_{1,2,3}^2\) and the quartic couplings \(\lambda_{1,2,3,4}\), \(\rho_{1,2}\), and \(\alpha_{1,2,3}\) are real.

After using the stationarity conditions to eliminate the quadratic mass parameters, the CP-even scalar mass matrix in the basis \((\phi_{H10},\phi_{H20},\phi_{R0})\) is given by
\begin{eqnarray}
&&\mathcal M_h^2=\begin{pmatrix}
M_{11}&M_{12}&(\alpha_1v_1-2\alpha_2v_2)v_R\\
M_{12}&M_{22}&[(\alpha_1+\alpha_3)v_2-2\alpha_2v_1]v_R\\
(\alpha_1v_1-2\alpha_2v_2)v_R&[(\alpha_1+\alpha_3)v_2-2\alpha_2v_1]v_R&2\rho_1v_R^2
\end{pmatrix},
\label{eq:cp-even-matrix}
\end{eqnarray}
where
\begin{eqnarray}
&&M_{11}={}2\lambda_1v_1^2+2(2\lambda_2+\lambda_3)v_2^2
 -4\lambda_4v_1v_2+\frac{\alpha_3v_2^2v_R^2}{2(v_1^2-v_2^2)},\nonumber\\
&&M_{22}={}2\lambda_1v_2^2+2(2\lambda_2+\lambda_3)v_1^2
 -4\lambda_4v_1v_2+\frac{\alpha_3v_1^2v_R^2}{2(v_1^2-v_2^2)},\nonumber\\
&&M_{12}={}2(\lambda_1+2\lambda_2+\lambda_3)v_1v_2
 -2\lambda_4(v_1^2+v_2^2)-\frac{\alpha_3v_1v_2v_R^2}{2(v_1^2-v_2^2)}.
\label{eq:cp-even-entries}
\end{eqnarray}
The matrix is diagonalized by \(Z^H\),
\begin{eqnarray}
&&Z^H\mathcal M_h^2Z^{H,\dagger}=\operatorname{diag}\!\left(m_{h_1}^2,m_{h_2}^2,m_{h_3}^2\right).
\label{eq:scalar-diagonalization}
\end{eqnarray}
Here, \(h_1\) is the scalar considered as a possible explanation of the excesses near \(95\) GeV, and \(h_2\) is identified with the observed Higgs boson near \(125\) GeV.

\subsection{Gauge sector}
\label{sec:gauge-sector}

After symmetry breaking, the gauge-boson masses arise from the scalar kinetic terms~\cite{dev2016},
\begin{eqnarray}
&&\mathcal L_{\mathrm{kin}}
=\operatorname{Tr}\!\left[(D_\mu\Phi)^\dagger D^\mu\Phi\right]
+\operatorname{Tr}\!\left[(D_\mu\Delta_R)^\dagger D^\mu\Delta_R\right],
\label{eq:scalar-kinetic}
\end{eqnarray}
with the covariant derivatives
\begin{eqnarray}
&&D_\mu\Phi
=\partial_\mu\Phi-\frac{i g_L}{2}\big(\vec W_{L\mu}\cdot\vec\sigma\big)\Phi
+\frac{i g_R}{2}\Phi\big(\vec W_{R\mu}\cdot\vec\sigma\big),\nonumber\\
&&D_\mu\Delta_R
=\partial_\mu\Delta_R-\frac{i g_R}{2}\big[\vec W_{R\mu}\cdot\vec\sigma,\Delta_R\big]
-i g_{BL} B_\mu\Delta_R.
\label{eq:scalar-covariant-derivatives}
\end{eqnarray}
Here \(\sigma_a\) are the Pauli matrices, and \(g_{BL}\) is the \(U(1)_{B-L}\) gauge coupling. Motivated by left--right exchange symmetry, we choose \(g_R=g_L\simeq0.65\) as a benchmark \cite{heeck2015,garcia2015}.

For \(v_R\gg v\), the gauge-boson masses are approximately given by~\cite{duka2000}
\begin{eqnarray}
&&m_W^2\simeq\frac{g_L^2v^2}{4},\qquad 
m_{W_R}^2\simeq\frac{g_R^2v_R^2}{2},\nonumber\\
&&m_Z^2\simeq\frac{g_L^2v^2}{4c_{\theta_W}^2},\qquad 
m_{Z'}^2\simeq(g_R^2+g_{BL}^2)v_R^2,
\label{eq:gauge-masses}
\end{eqnarray}
where \(\theta_W\) is the weak mixing angle and \(g_{BL}=g_Ls_{\theta_W}/\sqrt{c_{2\theta_W}}\). Here and below, \(s_x\equiv\sin x\), \(c_x\equiv\cos x\), and \(t_x\equiv\tan x\). Current collider searches place lower bounds in the multi-TeV range on the masses of these gauge bosons. With \(g_R=g_L\), ATLAS sets a lower bound of approximately \(6.4\) TeV on the \(W_R\) mass in specific right-handed-neutrino mass regions~\cite{atlas2023}, and a reinterpretation of ATLAS dilepton searches within the minimal LRSM gives a lower bound of approximately \(5.4\) TeV on the \(Z'\) mass~\cite{lichtenstein2026}. For \(g_R\simeq0.65\), the \(W_R\) mass bound corresponds to \(v_R\gtrsim14\) TeV through Eq.~(\ref{eq:gauge-masses}).

The charged gauge fields are related to the physical states by
\begin{eqnarray}
&&\begin{pmatrix}W_1\\W_2\\W_{R,1}\\W_{R,2}\end{pmatrix}
=Z^W\begin{pmatrix}W^-\\W^+\\W_R^-\\W_R^+\end{pmatrix},\qquad
Z^W=\frac{1}{\sqrt2}\begin{pmatrix}
c_{\phi_W}&c_{\phi_W}&-s_{\phi_W}&-s_{\phi_W}\\
-ic_{\phi_W}&ic_{\phi_W}&is_{\phi_W}&-is_{\phi_W}\\
s_{\phi_W}&s_{\phi_W}&c_{\phi_W}&c_{\phi_W}\\
-is_{\phi_W}&is_{\phi_W}&-ic_{\phi_W}&ic_{\phi_W}
\end{pmatrix},
\label{eq:charged-gauge-rotation}
\end{eqnarray}
where \(\phi_W\) is the mixing angle between \(W\) and \(W_R\). It satisfies
\begin{eqnarray}
&&t_{2\phi_W}=\frac{2v_1v_2}{v_R^2}.
\label{eq:charged-gauge-angle}
\end{eqnarray}

The neutral gauge fields are related to the physical states by
\begin{eqnarray}
&\begin{pmatrix}B\\W_3\\W_{3R}\end{pmatrix}
=Z^Z\begin{pmatrix}\gamma\\Z\\Z'\end{pmatrix},&\nonumber\\[1ex]
&Z^Z={\setlength{\arraycolsep}{10pt}\begin{pmatrix}
\sqrt{c_{2\theta_W}}
&-\dfrac{s_{\theta_W}\sqrt{c_{2\theta_W}}}{c_{\theta_W}}c_{\phi_Z}+t_{\theta_W}s_{\phi_Z}
&-\dfrac{s_{\theta_W}\sqrt{c_{2\theta_W}}}{c_{\theta_W}}s_{\phi_Z}-t_{\theta_W}c_{\phi_Z}\\[1ex]
s_{\theta_W}&c_{\theta_W}c_{\phi_Z}&c_{\theta_W}s_{\phi_Z}\\[1ex]
s_{\theta_W}&-s_{\theta_W}t_{\theta_W}c_{\phi_Z}-\dfrac{\sqrt{c_{2\theta_W}}}{c_{\theta_W}}s_{\phi_Z}
&-s_{\theta_W}t_{\theta_W}s_{\phi_Z}+\dfrac{\sqrt{c_{2\theta_W}}}{c_{\theta_W}}c_{\phi_Z}
\end{pmatrix}},&
\label{eq:neutral-gauge-mixing}
\end{eqnarray}
where \(\phi_Z\) is the mixing angle between \(Z\) and \(Z'\). It satisfies
\begin{eqnarray}
&&s_{2\phi_Z}=-\frac{g_L^2v^2\sqrt{c_{2\theta_W}}}
{2c_{\theta_W}^2(m_{Z'}^2-m_Z^2)}
\simeq-\frac{v^2(c_{2\theta_W})^{3/2}}{2v_R^2c_{\theta_W}^4}.
\label{eq:neutral-gauge-angle}
\end{eqnarray}

\subsection{Triplet fermions and dark matter}
\label{sec:dark-sector}

The LRSM is extended by three \(SU(2)_R\)-triplet Weyl fermions, \(T_1\), \(T_2\), and \(T_3\)~\cite{berlin2016}, which are parametrized as
\begin{equation}
T_1=\begin{pmatrix}t_1^0/\sqrt2&t_1^+\\t_1^-&-t_1^0/\sqrt2\end{pmatrix},\;
T_2=\begin{pmatrix}t_2^+/\sqrt2&t_2^{++}\\t_2^0&-t_2^+/\sqrt2\end{pmatrix},\;
T_3=\begin{pmatrix}t_3^-/\sqrt2&t_3^0\\t_3^{--}&-t_3^-/\sqrt2\end{pmatrix}\hspace{0.4em}.
\end{equation}
The triplets have canonical kinetic terms, \(\mathcal L_{\rm kin}=\sum_{a=1}^3\operatorname{Tr}(T_a^\dagger i\bar\sigma^\mu D_\mu T_a)\). The remaining renormalizable terms involving them are
\begin{equation}
\mathcal L_T\supset{}-\frac12 M_1\operatorname{Tr}(T_1^2)
-M_{23}\operatorname{Tr}(T_2T_3)
-\lambda_1^T\operatorname{Tr}(T_3T_1\Delta_R)
-\lambda_2^T\operatorname{Tr}(T_2T_1\Delta_R^\dagger)+\mathrm{H.c.},
\label{eq:triplet-lagrangian}
\end{equation}
where \(M_1\) and \(M_{23}\) are mass parameters, and \(\lambda_{1,2}^T\) are real, dimensionless Yukawa couplings.

After \(\Delta_R\) acquires its VEV, the fermion mass terms take the matrix form
\begin{equation}
\mathcal L_{\rm mass}={}-\frac12
\begin{pmatrix}t_1^0&t_2^0&t_3^0\end{pmatrix}
\mathcal M_0\begin{pmatrix}t_1^0\\t_2^0\\t_3^0\end{pmatrix}
-\begin{pmatrix}t_1^+&t_2^+\end{pmatrix}
\mathcal M_+\begin{pmatrix}t_1^-\\t_3^-\end{pmatrix}
-M_{23}t_2^{++}t_3^{--}+\mathrm{H.c.},
\label{eq:triplet-mass-lagrangian}
\end{equation}
where
\begin{eqnarray}
&&\mathcal M_0=\begin{pmatrix}
M_1&\tfrac12\lambda_2^Tv_R&-\tfrac12\lambda_1^Tv_R\\
\tfrac12\lambda_2^Tv_R&0&M_{23}\\
-\tfrac12\lambda_1^Tv_R&M_{23}&0
\end{pmatrix},
\label{eq:neutral-triplet-mass}\\
&&\mathcal M_+=\begin{pmatrix}M_1&\tfrac12\lambda_1^Tv_R\\-\tfrac12\lambda_2^Tv_R&M_{23}\end{pmatrix}.
\label{eq:charged-triplet-mass}
\end{eqnarray}
After diagonalizing the mass matrix \(\mathcal M_0\), we obtain three neutral Majorana mass eigenstates \(\chi_i^0\) (\(i=1,2,3\)), whose components along the gauge eigenstates are given by
\begin{eqnarray}
&&\chi_i^0=N_{i1}t_1^0+N_{i2}t_2^0+N_{i3}t_3^0,\qquad i=1,2,3.
\end{eqnarray}
Here, \(N\) is the unitary matrix that diagonalizes the neutral-fermion mass matrix \(\mathcal M_0\). The charged mass matrix gives two singly charged Dirac fermions, \(\chi_i^\pm\) (\(i=1,2\)); the charged gauge eigenstates can be expressed in terms of these states as
\begin{eqnarray}
&&t_1^-=U_{11}\chi_1^-+U_{12}\chi_2^-,\qquad
t_3^-=U_{21}\chi_1^-+U_{22}\chi_2^-,\nonumber\\
&&t_1^+=V_{11}\chi_1^++V_{12}\chi_2^+,\qquad
t_2^+=V_{21}\chi_1^++V_{22}\chi_2^+.
\end{eqnarray}
The matrices \(U\) and \(V\) describe the mixing of the negatively and positively charged fermions, respectively, and together diagonalize the charged-fermion mass matrix \(\mathcal M_+\). For \(\chi_1^0\) to be the dark matter candidate, it must be lighter than the singly and doubly charged fermions:
\begin{eqnarray}
&&m_{\chi_1^0}<\min\{m_{\chi_1^\pm},m_{\chi^{\pm\pm}}\},
\label{eq:neutral-dark-matter-condition}
\end{eqnarray}
where \(m_{\chi^{\pm\pm}}=|M_{23}|\) is the mass of the doubly charged Dirac fermion.
Motivated by LEP chargino searches~\cite{lepchargino2001}, we set the lower limit of \(M_{23}\) at \(100\,\mathrm{GeV}\).

\section{Dark Matter and Higgs Phenomenology}
\label{sec:phenomenology}

In this section, we analyze the dark matter relic abundance, scattering cross sections with nucleons, and Higgs boson signal strengths.

\subsection{Relic density}
\label{sec:relic-density}

The relic abundance of \(\chi_1^0\) is affected by both annihilation and coannihilation processes, with the coannihilation partners also decaying into \(\chi_1^0\) \cite{edsjo2003}. Therefore, the total number density \(n\) is the sum of the number densities of dark matter and its coannihilation partners, i.e., \(n=\sum_i n_i\). Assuming chemical equilibrium among these particles, their relative number densities satisfy \(n_i/n\simeq n_i^{\rm eq}/n^{\rm eq}\), where \(n^{\rm eq}\) is the equilibrium number density. The evolution of \(n\) is then described by the Boltzmann equation~\cite{yang2024}
\begin{eqnarray}
&&\frac{dn}{dt}+3Hn=-\langle\sigma_{\rm eff}v\rangle
\left[n^2-(n^{\rm eq})^2\right],
\label{eq:boltzmann}
\end{eqnarray}
where \(H\) is the Hubble parameter, and \(\langle\sigma_{\rm eff}v\rangle\) is the effective thermally averaged annihilation cross section. In the nonrelativistic equilibrium approximation, the equilibrium weights are
\begin{eqnarray}
&&r_i(x)\equiv\frac{n_i^{\rm eq}}{n^{\rm eq}}
=\frac{g_i(1+\Delta_i)^{3/2}e^{-x\Delta_i}}{g_{\rm eff}(x)},
\end{eqnarray}
where \(x=m_{\chi_1^0}/T\), \(\Delta_i=(m_i-m_{\chi_1^0})/m_{\chi_1^0}\), and \(g_i\) counts the internal degrees of freedom of species \(i\), \(g_{\rm eff}(x)=\sum_i g_i(1+\Delta_i)^{3/2}e^{-x\Delta_i}\). The effective cross section is \(\sigma_{\rm eff}=\sum_{i,j}\sigma_{ij}r_i r_j\), where \(\sigma_{ij}\) denotes the annihilation or coannihilation cross section of particles \(i\) and \(j\) into all allowed final states.

The relic density can be calculated by
\begin{eqnarray}
&&\Omega_\chi h^2\simeq
\frac{1.07\times10^9\,\mathrm{GeV}^{-1}}{m_{\rm Pl}\sqrt{g_*(T_F)}\,J(x_F)},
\label{eq:relic-density}
\end{eqnarray}
where \(m_{\rm Pl}=1.22\times10^{19}\,\mathrm{GeV}\) is the Planck mass, and \(g_*(T_F)\) is the effective number of relativistic degrees of freedom at the freeze-out temperature \(T_F\), which can be estimated from the condition \(\left.\langle\sigma_{\rm eff}v\rangle n\right|_{T=T_F}\simeq H(T_F)\). Defining \(x_F=m_{\chi_1^0}/T_F\), the integral \(J(x_F)\) is given by
\begin{eqnarray}
&&J(x_F)=\int_{x_F}^{\infty}\frac{\langle\sigma_{\rm eff}v\rangle}{x^2}\,dx.
\label{eq:relic-integral}
\end{eqnarray}

\subsection{Scattering cross sections with nucleons}
\label{sec:direct-detection}

At tree level, \(\chi_1^0\) scatters elastically off nucleons through CP-even scalar and neutral gauge boson exchange, giving rise to spin-independent and spin-dependent interactions, respectively. The scalar-mediated contribution can be suppressed when bidoublet--triplet mixing is small. For neutral gauge boson exchange, the \(Z\) contribution is suppressed by the small \(Z\)--\(Z'\) mixing, while the \(Z'\) contribution is suppressed by its large mass. Taking into account that \(\chi_1^0\) is a Majorana fermion, and neglecting higher-order terms in velocity and momentum transfer, the effective Lagrangian for the scattering process \(\chi_1^0+q\to\chi_1^0+q\) can be written as~\cite{yang2024,freytsis2011}
\begin{eqnarray}
&&\mathcal L_{\rm eff}=C_f^{\rm SI}\bar\chi_1^0\chi_1^0\bar f f+C_f^{\rm SD}\bar\chi_1^0\gamma_\mu\gamma_5\chi_1^0\bar f\gamma^\mu\gamma_5 f,
\label{eq:direct-detection-matching}
\end{eqnarray}
where \(C_f^{\rm SI}\) and \(C_f^{\rm SD}\) are the effective couplings between the dark matter particle \(\chi_1^0\) and quark \(f\) for spin-independent (SI) and spin-dependent (SD) scattering, respectively.

The SI scattering cross section can be expressed as \cite{freytsis2011}
\begin{eqnarray}
&&\sigma_p^{\rm SI}=\frac{4m_{\chi_1^0}^2m_N^2}{\pi(m_{\chi_1^0}+m_N)^2}
\left(\frac{Z_p f^p+(A-Z_p)f^n}{A}\right)^2,
\label{eq:si-nucleon}
\end{eqnarray}
where \(m_N\) is the nucleon mass, \(Z_p\) is the proton number, and \(A\) is the total number of nucleons. The factors \(f^{p,n}\) are given by
\begin{eqnarray}
&&f_{p,n}={}\sum_{f=u,d,s}f_{Tf}^{p,n}\frac{C_f^{\rm SI}m_N}{m_f}  +\frac{2}{27}\left(1-\sum_{f=u,d,s}f_{Tf}^{p,n}\right)
\sum_{f=c,b,t}\frac{C_f^{\rm SI}m_N}{m_f},
\end{eqnarray}
where the scalar form factors take the values \cite{chao2019}
\begin{eqnarray}
&&f_{Tu}^p=0.0153,\quad f_{Td}^p=0.0191,\quad f_{Ts}^p=0.0447,\nonumber\\
&&f_{Tu}^n=0.0110,\quad f_{Td}^n=0.0273,\quad f_{Ts}^n=0.0447.
\label{eq:nucleon-scalar-form-factors}
\end{eqnarray}

Similarly, the SD scattering cross sections can be written as \cite{freytsis2011}
\begin{eqnarray}
&&\sigma_{p,n}^{\rm SD}=\frac{12m_{\chi_1^0}^2m_N^2}{\pi(m_{\chi_1^0}+m_N)^2}\left|\sum_{f=u,d,s}C_f^{\rm SD}\Delta_f^{p,n}\right|^2,
\label{eq:sd-nucleon}
\end{eqnarray}
where the spin contributions take the values \cite{airapetian2007}
\begin{eqnarray}
&&\Delta_u^p=\Delta_d^n=0.842,\qquad
\Delta_d^p=\Delta_u^n=-0.427,\qquad
\Delta_s^p=\Delta_s^n=-0.085.
\label{eq:nucleon-spin-contributions}
\end{eqnarray}
Note that if \(\chi_1^0\) is only a component of the total dark matter, the \(\chi_1^0\)--nucleon scattering cross section should be rescaled by a factor of \(\Omega_\chi h^2/0.12\).

\subsection{Higgs signal strengths}
\label{sec:higgs-signals}

The signal strengths for the \(125\) GeV Higgs boson decay channels are defined by~\cite{arbey2013,dongHiggs}
\begin{eqnarray}
&&\mu_{\gamma\gamma,VV^*}^{\rm ggF}(125)
=\frac{\sigma_{\rm NP}(\mathrm{ggF})}{\sigma_{\rm SM}(\mathrm{ggF})}
  \frac{\operatorname{Br}_{\rm NP}(h_{125}\to\gamma\gamma,VV^*)}
       {\operatorname{Br}_{\rm SM}(h_{125}\to\gamma\gamma,VV^*)},
\qquad V=W,Z,\nonumber\\
&&\mu_{f\bar f}^{\rm VBF}(125)
=\frac{\sigma_{\rm NP}(\mathrm{VBF})}{\sigma_{\rm SM}(\mathrm{VBF})}
  \frac{\operatorname{Br}_{\rm NP}(h_{125}\to f\bar f)}
       {\operatorname{Br}_{\rm SM}(h_{125}\to f\bar f)},
\qquad f=b,\tau,c,
\label{eq:mu125-definitions}
\end{eqnarray}
where NP denotes new physics, and ggF and VBF denote gluon fusion and vector boson fusion, respectively. The production cross-section ratios can be approximated by
\begin{eqnarray}
&&\frac{\sigma_{\rm NP}(\mathrm{ggF})}{\sigma_{\rm SM}(\mathrm{ggF})}
\simeq\frac{\Gamma_{\rm NP}(h_{125}\to gg)}{\Gamma_{\rm SM}(h_{125}\to gg)},
\qquad
\frac{\sigma_{\rm NP}(\mathrm{VBF})}{\sigma_{\rm SM}(\mathrm{VBF})}
\simeq\frac{\Gamma_{\rm NP}(h_{125}\to VV^*)}{\Gamma_{\rm SM}(h_{125}\to VV^*)}.
\label{eq:higgs-production-ratios}
\end{eqnarray}
The NP and SM branching ratios are given by \(\operatorname{Br}_{\rm NP}(\cdots)=\Gamma_{\rm NP}(\cdots)/\Gamma_{\rm NP}^{125}\) and \(\operatorname{Br}_{\rm SM}(\cdots)=\Gamma_{\rm SM}(\cdots)/\Gamma_{\rm SM}^{125}\), respectively.
We approximate the NP total width of \(h_{125}\) by retaining the dominant decay channels:
\begin{eqnarray}
&&\Gamma_{\rm NP}^{125}\simeq{}
\sum_{f=b,c,\tau}\Gamma_{\rm NP}(h_{125}\to f\bar f)
+\sum_{V=W,Z}\Gamma_{\rm NP}(h_{125}\to VV^*)\nonumber\\
&&\qquad +\Gamma_{\rm NP}(h_{125}\to gg)+\Gamma_{\rm NP}(h_{125}\to\gamma\gamma).
\label{eq:higgs-total-width}
\end{eqnarray}
The SM total width is evaluated using the same channels and approximation.
Using these relations, we obtain
\begin{eqnarray}
&&\mu_{\gamma\gamma}^{\rm ggF}(125)
\simeq\frac{\Gamma_{\rm SM}^{125}}{\Gamma_{\rm NP}^{125}}
 \frac{\Gamma_{\rm NP}(h_{125}\to gg)}{\Gamma_{\rm SM}(h_{125}\to gg)}
 \frac{\Gamma_{\rm NP}(h_{125}\to\gamma\gamma)}{\Gamma_{\rm SM}(h_{125}\to\gamma\gamma)},\nonumber\\
&&\mu_{VV^*}^{\rm ggF}(125)
\simeq\frac{\Gamma_{\rm SM}^{125}}{\Gamma_{\rm NP}^{125}}
 \frac{\Gamma_{\rm NP}(h_{125}\to gg)}{\Gamma_{\rm SM}(h_{125}\to gg)}
 \left|g^{h_{125}VV}\right|^2,
\qquad V=W,Z,\nonumber\\
&&\mu_{f\bar f}^{\rm VBF}(125)
\simeq\frac{\Gamma_{\rm SM}^{125}}{\Gamma_{\rm NP}^{125}}
 \left|g^{h_{125}VV}\right|^2
 \left|g^{h_{125}ff}\right|^2,
\qquad f=b,\tau,c,
\label{eq:mu125}
\end{eqnarray}
where
\begin{eqnarray}
&&\frac{\Gamma_{\rm NP}(h_{125}\to VV^*)}{\Gamma_{\rm SM}(h_{125}\to VV^*)}
\simeq\left|g^{h_{125}VV}\right|^2,
\qquad
\frac{\Gamma_{\rm NP}(h_{125}\to f\bar f)}{\Gamma_{\rm SM}(h_{125}\to f\bar f)}
=\left|g^{h_{125}ff}\right|^2.
\label{eq:higgs-width-coupling-ratios}
\end{eqnarray}

The one-loop gluon width is \cite{dev2017light,dev2017displaced,djouadi2008}
\begin{eqnarray}
&&\Gamma_{\rm NP}(h_{125}\to gg)=\frac{G_F\alpha_s^2m_{h_{125}}^3}{64\sqrt2\pi^3}
\left|\sum_{q=u,d,s,c,b,t}g^{h_{125}qq}A_{1/2}(x_q)\right|^2,
\label{eq:gluon-width}
\end{eqnarray}
where \(x_a=m_{h_{125}}^2/(4m_a^2)\). The collider lower bound requires a heavy \(W_R\), implying a large \(v_R\). The charged scalars \(H^\pm\) and \(H^{\pm\pm}\) are also heavy, so the loop contributions of these particles to \(h_{125}\to\gamma\gamma\) are negligible. The diphoton decay width is therefore given by
\begin{eqnarray}
&&\Gamma_{\rm NP}(h_{125}\to\gamma\gamma)
={}\frac{G_F\alpha^2m_{h_{125}}^3}{128\sqrt2\pi^3}
\Bigg|\sum_{f=u,d,\ell}
 N_cQ_f^2g^{h_{125}ff}A_{1/2}(x_f)\nonumber\\
&&\qquad +g^{h_{125}WW}A_1(x_W)+\sum_{i=1}^{2}\frac{m_W}{m_{\chi_i^\pm}}
 g^{h_{125}\chi_i^+\chi_i^-}A_{1/2}(x_{\chi_i^\pm})\Bigg|^2,
\label{eq:diphoton_width}
\end{eqnarray}
where \(Q_f\) is the dimensionless electric charge number of fermion \(f\). The loop functions are
\begin{eqnarray}
&&A_{1/2}(x)=\frac{2[x+(x-1)g(x)]}{x^2}, \qquad A_1(x)=-\frac{2x^2+3x+3(2x-1)g(x)}{x^2},
\label{eq:A12}
\end{eqnarray}
with
\begin{eqnarray}
&&g(x)=\begin{cases}
\arcsin^2\sqrt{x},&x\leq1,\\[1ex]
-\dfrac14\left[\ln\!\dfrac{1+\sqrt{1-1/x}}{1-\sqrt{1-1/x}}-i\pi\right]^2,
&x>1.
\end{cases}
\label{eq:loop-function}
\end{eqnarray}

The off-shell vector-boson decay widths are
\begin{eqnarray}
&&\Gamma_{\rm NP}(h_{125}\to WW^*)
=\frac{3e^4m_{h_{125}}}{512\pi^3s_{\theta_W}^4}
\left|g^{h_{125}WW}\right|^2F\!\left(\frac{m_W}{m_{h_{125}}}\right),\nonumber\\
&&\Gamma_{\rm NP}(h_{125}\to ZZ^*)
=\frac{e^4m_{h_{125}}}{2048\pi^3s_{\theta_W}^4c_{\theta_W}^4}
\left|g^{h_{125}ZZ}\right|^2
\left(7-\frac{40}{3}s_{\theta_W}^2+\frac{160}{9}s_{\theta_W}^4\right)
F\!\left(\frac{m_Z}{m_{h_{125}}}\right),
\label{eq:higgs-vector-width}
\end{eqnarray}
where
\begin{eqnarray}
&&F(x)={}-(1-x^2)\left(\frac{47}{2}x^2-\frac{13}{2}+\frac{1}{x^2}\right)
-3(1-6x^2+4x^4)\ln x\nonumber\\
&&\qquad +\frac{3(1-8x^2+20x^4)}{\sqrt{4x^2-1}}
\arccos\!\left(\frac{3x^2-1}{2x^3}\right),\qquad \frac12<x<1.
\label{eq:offshell-function}
\end{eqnarray}
The tree-level fermionic decay width is
\begin{eqnarray}
&&\Gamma_{\rm NP}(h_{125}\to f\bar f)
=\frac{N_cG_Fm_f^2m_{h_{125}}}{4\sqrt2\pi}
\left|g^{h_{125}ff}\right|^2
\left(1-\frac{4m_f^2}{m_{h_{125}}^2}\right)^{3/2}.
\label{eq:higgs-fermion-width}
\end{eqnarray}

Following the same procedure as for \(h_{125}\), the signal strengths for the \(95\) GeV scalar \(h_{95}\) can be written as
\begin{eqnarray}
&&\mu_{\gamma\gamma}^{\rm ggF}(95)
=\frac{\sigma_{\rm NP}(\mathrm{ggF})}{\sigma_{\rm SM}(\mathrm{ggF})}
  \frac{\operatorname{Br}_{\rm NP}(h_{95}\to\gamma\gamma)}
       {\operatorname{Br}_{\rm SM}(h_{95}\to\gamma\gamma)}
\nonumber\\
&&\qquad \simeq\frac{\Gamma_{\rm SM}^{95}}{\Gamma_{\rm NP}^{95}}
 \frac{\Gamma_{\rm NP}(h_{95}\to gg)}{\Gamma_{\rm SM}(h_{95}\to gg)}
 \frac{\Gamma_{\rm NP}(h_{95}\to\gamma\gamma)}{\Gamma_{\rm SM}(h_{95}\to\gamma\gamma)},
\label{eq:mu95}\\
&&\mu_{b\bar b}^{ZH}(95)
=\frac{\sigma_{\rm NP}(ZH)}{\sigma_{\rm SM}(ZH)}
  \frac{\operatorname{Br}_{\rm NP}(h_{95}\to b\bar b)}
       {\operatorname{Br}_{\rm SM}(h_{95}\to b\bar b)}
\nonumber\\
&&\qquad \simeq\frac{\Gamma_{\rm SM}^{95}}{\Gamma_{\rm NP}^{95}}
 \left|g^{h_{95}ZZ}\right|^2
 \frac{\Gamma_{\rm NP}(h_{95}\to b\bar b)}{\Gamma_{\rm SM}(h_{95}\to b\bar b)}.
\label{eq:mu95-bb}
\end{eqnarray}
where \(ZH\) denotes Higgs production in association with a \(Z\) boson at LEP. The corresponding partial widths are calculated in the same way as for \(h_{125}\), using the mass and couplings of \(h_{95}\).

To understand the Higgs signal strengths qualitatively, we derive approximate expressions in terms of scalar mixing. In this discussion, \(h_1\) can be identified with the \(95\) GeV state \(h_{95}\), and \(h_2\) with the Higgs boson \(h_{125}\) near \(125\) GeV. To simplify the discussion, we assume \(v_2/v_1\ll1\) and neglect terms containing \(v_2\) in the following approximation. The constraints from \(K\)--\(\bar K\) and \(B\)--\(\bar B\) mixing require the mass of \(h_3\) (which originates predominantly from the bidoublet \(\Phi\)) to be much larger than the masses of \(h_1\) and \(h_2\)~\cite{zhang2008fcnc,maiezza2010}. For \(h_1\) and \(h_2\) to remain much lighter than \(h_3\) without large cancellations in the scalar mass matrix, the mixing between the heavy and light scalar sectors must be small. We therefore temporarily neglect the mixing of \(\phi_{H20}\) with \(\phi_{H10}\) and \(\phi_{R0}\) in the following approximate derivation~\cite{dev2017light,maiezza2017higgs}.

Based on the above discussion, the mass-squared matrix in the basis \((\phi_{H10},\phi_{R0})\) approximately satisfies
\begin{eqnarray}
&&\mathcal M_{\rm light}^{2}\simeq R^{T}
\begin{pmatrix}m_{h_1}^{2}&0\\0&m_{h_2}^{2}\end{pmatrix}R,
\label{eq:light-scalar-mixing}
\end{eqnarray}
where the orthogonal matrix \(R\) is
\begin{eqnarray}
&&R=\begin{pmatrix}s_{95}&c_{95}\\c_{95}&-s_{95}\end{pmatrix},
\qquad s_{95}^{2}+c_{95}^{2}=1.
\label{eq:light-scalar-rotation}
\end{eqnarray}
The two light states are therefore given by
\begin{eqnarray}
&&\begin{pmatrix}h_1\\h_2\end{pmatrix}
\simeq R\begin{pmatrix}\phi_{H10}\\\phi_{R0}\end{pmatrix}
=\begin{pmatrix}
s_{95}\phi_{H10}+c_{95}\phi_{R0}\\
c_{95}\phi_{H10}-s_{95}\phi_{R0}
\end{pmatrix}.
\label{eq:light-scalar-state-components}
\end{eqnarray}
The coefficients of the bidoublet component \(\phi_{H10}\) in \(h_1\) and \(h_2\) are thus \(s_{95}\) and \(c_{95}\), respectively. The upper-left matrix element of \(\mathcal M_{\rm light}^{2}\) is
\begin{eqnarray}
&&M_{\mathrm{light},11}\simeq m_{h_1}^{2}s_{95}^{2}+m_{h_2}^{2}c_{95}^{2}
=m_{h_1}^{2}s_{95}^{2}+m_{h_2}^{2}(1-s_{95}^{2}),
\label{eq:light-scalar-diagonal-entry}
\end{eqnarray}
which gives
\begin{eqnarray}
&&s_{95}^{2}\simeq\frac{m_{h_2}^{2}-M_{\mathrm{light},11}}{m_{h_2}^{2}-m_{h_1}^{2}}.
\label{eq:light-scalar-mixing-weight}
\end{eqnarray}

In this approximation, the couplings of \(h_{95}\) to SM particles are approximately \(s_{95}\) times the corresponding SM values, so its gluon-fusion production cross section scales as \(s_{95}^2\). When new-particle loop contributions and additional decay modes are negligible, its partial widths and total width scale by the same factor, leaving its branching ratios approximately unchanged. The \(95\) GeV diphoton signal strength \(\mu_{\gamma\gamma}^{95}\) is therefore approximately proportional to \(s_{95}^2\). Neglecting \(v_2\) and mixing with \(h_3\), \(\phi_{H10}\) is the bidoublet direction that couples to SM fermions and the \(W\) and \(Z\) bosons. Since its coefficient in \(h_2=h_{125}\) is \(c_{95}\), the corresponding couplings are approximately \(c_{95}\) times their SM values. When additional decay modes and new-particle loop contributions are negligible, its branching ratios remain approximately equal to the SM values. The \(125\) GeV signal strengths scale approximately as \(c_{95}^2=1-s_{95}^2\). Neglecting mixing with \(h_3\) and terms containing \(v_2\), the matrix element \(M_{\mathrm{light},11}\) is also related to the corresponding entry of the full CP-even mass-squared matrix by
\begin{eqnarray}
&&M_{\mathrm{light},11}\simeq M_{11}\simeq 2\lambda_1v_1^2.
\label{eq:light-scalar-M11}
\end{eqnarray}
When the other scalar parameters are adjusted to keep \(m_{h_1}\) and \(m_{h_2}\) near \(95\) and \(125\) GeV, respectively, increasing \(\lambda_1\) raises \(M_{\mathrm{light},11}\) and thereby reduces \(s_{95}^2\), suppressing both the \(95\) GeV \(\gamma\gamma\) and \(b\bar b\) signal strengths. Increasing \(\lambda_1\) also increases \(c_{95}^2\), thereby enhancing the \(125\) GeV Higgs boson signal strengths.

Following a similar derivation, the lower-right and off-diagonal matrix elements give the approximate relations for \(\rho_1\) and \(\alpha_1\). Neglecting the term proportional to \(v_2\), we obtain
\begin{eqnarray}
&&\rho_1\simeq\frac{m_{h_1}^{2}c_{95}^{2}+m_{h_2}^{2}s_{95}^{2}}{2v_R^{2}}
\simeq\frac{m_{h_1}^{2}+m_{h_2}^{2}-M_{11}}{2v_R^{2}},
\label{eq:light-scalar-rho1}
\end{eqnarray}
\begin{eqnarray}
&&\alpha_1\simeq\frac{(m_{h_1}^{2}-m_{h_2}^{2})s_{95}c_{95}}{v_1v_R}.
\label{eq:light-scalar-alpha1}
\end{eqnarray}

\section{Numerical analysis}

In this section, we present numerical results for dark matter--nucleon scattering cross sections, the dark matter relic abundance, and the Higgs sector. We use SPheno 4.0.5~\cite{spheno} to calculate the particle mass spectrum and micrOMEGAs 7.1.1~\cite{micromegas} to compute the dark matter relic abundance and direct-detection observables. We adopt \(\Omega_{\rm DM}h^2=0.1200\pm0.0012\)~\cite{planck2018} for the observed dark matter relic abundance and \(\mu_{\gamma\gamma}^{95}=0.24^{+0.09}_{-0.08}\) and \(\mu_{b\bar b}^{95}=0.117\pm0.057\)~\cite{biekotter2024} for the \(95\) GeV signal strengths. For the \(125\) GeV Higgs boson, we adopt \(m_{h_{125}}=125.13\pm0.11~\mathrm{GeV}\) and the signal strengths \(\mu_{\gamma\gamma}^{125}=1.10\pm0.06\), \(\mu_{WW^*}^{125}=1.00\pm0.08\), \(\mu_{ZZ^*}^{125}=1.02\pm0.08\), \(\mu_{b\bar b}^{125}=0.94\pm0.11\), and \(\mu_{\tau^+\tau^-}^{125}=0.91\pm0.09\) from the Particle Data Group~\cite{pdg2026}. In the scanned parameter region, the dominant Higgs signal strength constraints come from the \(\gamma\gamma\) and \(b\bar b\) channels. We require the relic abundance, the \(125\) GeV Higgs mass, and the \(95\) and \(125\) GeV Higgs boson signal strengths to lie within their respective \(3\sigma\) ranges. The mass of the \(95\) GeV scalar is restricted to \(93\leq m_{h_{95}}\leq97~\mathrm{GeV}\). For convenience, we define \(\lambda_1^T=y\sin\theta\) and \(\lambda_2^T=y\cos\theta\). With these experimental constraints imposed, we choose the following benchmark parameter values:
\begin{table}[t]
\centering
\caption{Ranges of the scanned parameters.}
\label{tab:scan-parameters}
\setlength{\tabcolsep}{10pt}
\begin{tabular*}{\textwidth}{@{\extracolsep{\fill}}|l|c|c|c|c|c|}
\hline
\textbf{Parameters} & \(v_R/\mathrm{TeV}\) & \(\tan\beta\) & \(\lambda_1\) & \(\lambda_2\) & \(\lambda_3\) \\ \hline
\textbf{Min} & \(14\) & \(1.0\times10^{-4}\) & \(0.12\) & \(0.7\) & \(0.3\) \\ \hline
\textbf{Max} & \(20\) & \(2.0\times10^{-4}\) & \(0.13\) & \(0.8\) & \(0.5\) \\ \hline
\end{tabular*}
\par\vspace{3pt}
\begin{tabular*}{\textwidth}{@{\extracolsep{\fill}}|l|c|c|c|c|c|}
\hline
\textbf{Parameters} & \(\lambda_4\) & \(\rho_2\) & \(\alpha_2\) & \(\alpha_3\) & \(M_{23}/\mathrm{TeV}\) \\ \hline
\textbf{Min} & \(-1.0\) & \(0.6\) & \(6.0\times10^{-3}\) & \(3.0\) & \(0.5\) \\ \hline
\textbf{Max} & \(-0.9\) & \(0.8\) & \(9.0\times10^{-3}\) & \(4.0\) & \(13\) \\ \hline
\end{tabular*}
\end{table}
\begin{eqnarray}
&&v_R = 17~\mathrm{TeV}, \quad \tan\beta = 1.6\times10^{-4}, \quad \lambda_1 = 0.124, \quad \lambda_2 = 0.75, \quad \lambda_3 = 0.4,\nonumber\\
&&\lambda_4 = -1, \quad \rho_1 = 1.7\times10^{-5}, \quad \rho_2 = 0.75, \quad \alpha_1 = 4.1\times10^{-4}, \quad \alpha_2 = 7.5\times10^{-3},\nonumber\\
&&\alpha_3 = 4, \quad M_1 = 15.5~\mathrm{TeV}, \quad M_{23} = 4.51~\mathrm{TeV}, \quad y = 0.1, \quad \tan\theta = 1.25.
\label{eq:benchmark-parameters}
\end{eqnarray}

At this benchmark point, the dark matter relic abundance is \(\Omega_\chi h^2=0.1197\). We next scan several model parameters simultaneously to identify regions consistent with the above experimental constraints. The parameter ranges used in the scan are summarized in Table~\ref{tab:scan-parameters}. At each scan point, \(\alpha_1\) and \(\rho_1\) are adjusted to satisfy the Higgs mass constraints. The parameters \(M_1=15.5\) TeV, \(y=0.1\), and \(\tan\theta=1.25\) are held fixed.


\begin{figure}[t]
\centering
\includegraphics[width=0.64\textwidth]{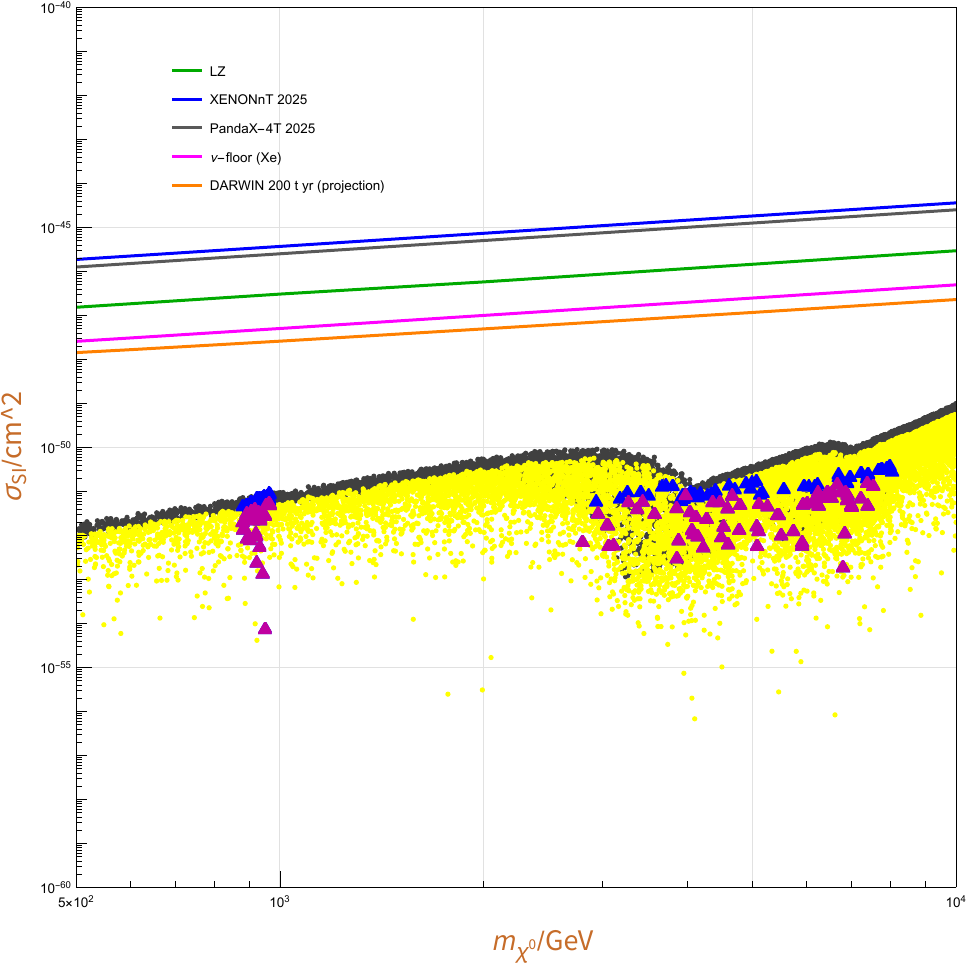}
\caption{Spin-independent dark matter--nucleon scattering cross section \(\sigma_{\rm SI}\) as a function of the dark matter mass \(m_{\chi_1^0}\). The gray points satisfy neither the relic abundance nor the Higgs signal strength constraints. The yellow points satisfy only the Higgs signal strength constraints, the blue triangles satisfy only the relic abundance constraint, and the dark magenta triangles satisfy both. The LZ~\cite{lz2024}, XENONnT~\cite{xenonnt2024}, and PandaX-4T~\cite{pandax2025} curves show the current experimental limits. The neutrino floor~\cite{billard2014} and projected DARWIN sensitivity~\cite{darwin2016} are also shown.}
\label{fig:si-scatter}
\end{figure}

Fig.~\ref{fig:si-scatter} shows the predicted spin-independent (SI) dark matter--nucleon scattering cross sections for the scanned parameter points as a function of the dark matter mass, together with the current experimental upper limits. In this model, the dark matter candidate \(\chi_1^0\) couples to \(\Delta_R\), whereas SM quarks couple to \(\Phi\). Scattering through scalar exchange therefore depends on the mixing between the neutral CP-even components of \(\Delta_R\) and \(\Phi\). In the scanned parameter region, the mixing between the neutral CP-even components of \(\Delta_R\) and \(\Phi\) is small, suppressing the scalar-exchange contribution to the scattering cross section. This suppression explains why the SI scattering cross sections shown in the figure lie well below the current experimental upper limits throughout the scanned parameter region. All scanned points therefore satisfy the direct-detection constraints, and we focus on the relic abundance and Higgs constraints in the following discussion.


\begin{figure}[t]
\centering
\includegraphics[width=0.45\textwidth]{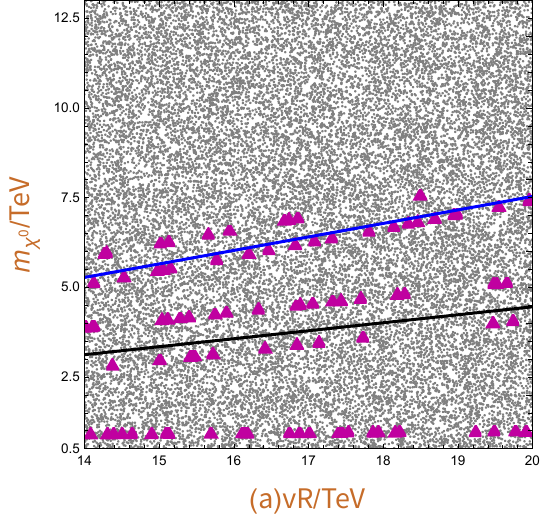}%
\hspace{0.5cm}%
\raisebox{-0.0024\textwidth}{%
  \includegraphics[width=0.4962\textwidth]{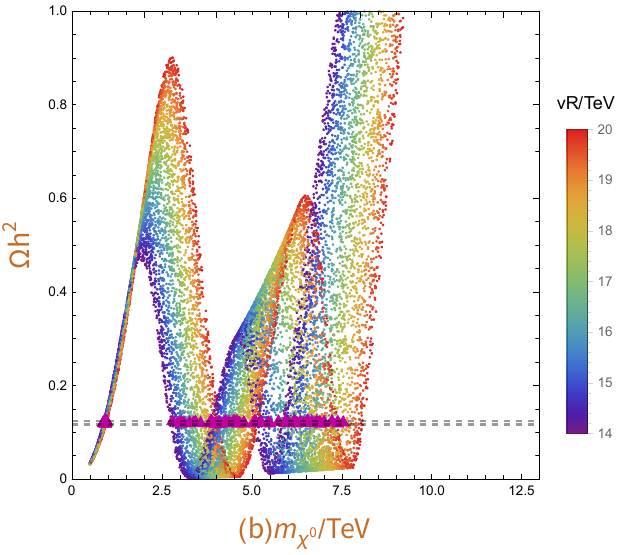}%
}
\caption{Panel (a) shows the dark matter mass \(m_{\chi_1^0}\) as a function of \(v_R\), with all scanned points shown in gray. The black and blue lines show \(m_{W_R}/2\) and \(m_{Z'}/2\) as functions of \(v_R\), respectively. Panel (b) shows the relic abundance as a function of \(m_{\chi_1^0}\), with the color scale indicating \(v_R\). The horizontal dashed lines indicate the \(3\sigma\) range of the observed relic abundance. In both panels, the dark magenta triangles mark points satisfying both the relic abundance and Higgs signal strength constraints.}
\label{fig:scan-summary}
\end{figure}

Fig.~\ref{fig:scan-summary}(a) shows the dark matter mass \(m_{\chi_1^0}\) as a function of \(v_R\) for the scanned parameter points. The black and blue lines indicate \(m_{W_R}/2\) and \(m_{Z'}/2\), respectively. The dark magenta triangles mark points satisfying both the relic abundance and Higgs signal strength constraints. The allowed points near the black and blue lines lie on both sides of the corresponding resonance lines. This pattern is also reflected in Fig.~\ref{fig:scan-summary}(b), where the relic abundance exhibits two dips associated with the \(W_R\) and \(Z'\) resonances for a given \(v_R\). The observed relic abundance can be reproduced on either side of each dip, yielding the allowed points on both sides of the corresponding resonance line in Fig.~\ref{fig:scan-summary}(a). These dips arise from enhanced annihilation and coannihilation when the center-of-mass energy of the incoming fermion pair approaches the mass of \(W_R\) or \(Z'\), reducing the dark matter relic abundance. %
\begin{figure}[t]
\centering
\includegraphics[width=0.34\textwidth]{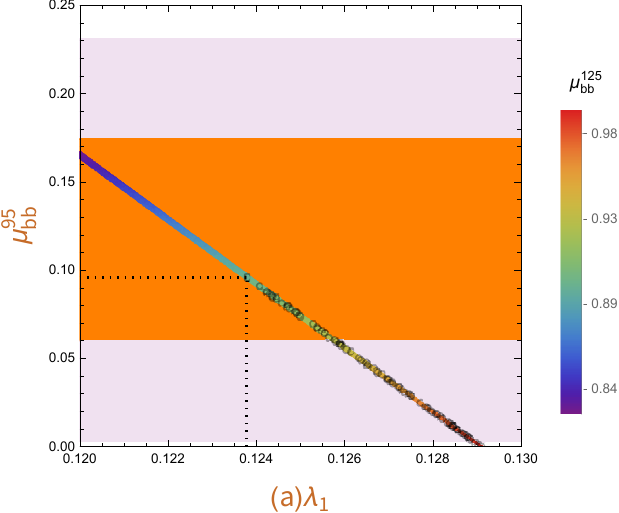}
\hspace{0.5cm}
\includegraphics[width=0.34\textwidth]{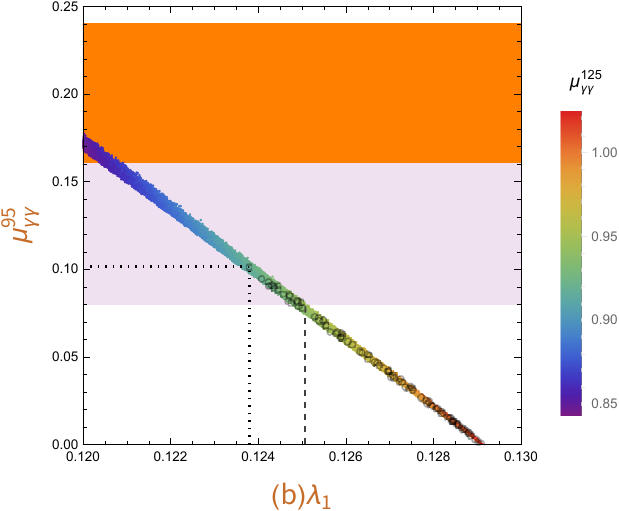}\\[1ex]
\includegraphics[width=0.34\textwidth]{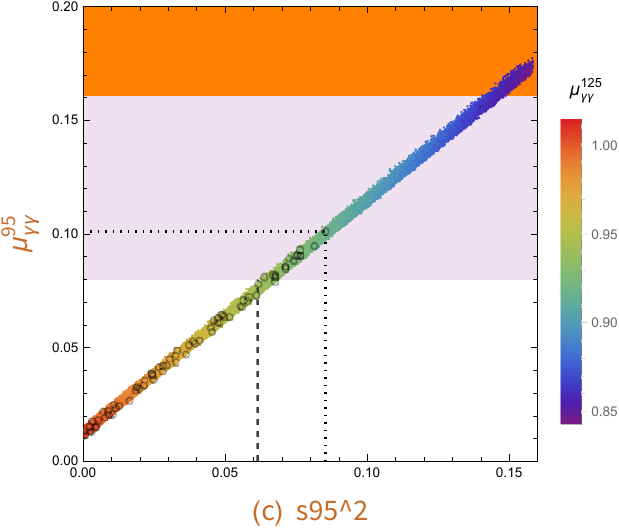}
\caption{Panel (a) shows the 95 GeV \(b\bar b\) signal strength as a function of \(\lambda_1\). Panels (b) and (c) show the 95 GeV \(\gamma\gamma\) signal strength as a function of \(\lambda_1\) and \(s_{95}^2\), respectively. The color scales indicate the corresponding 125 GeV signal strengths. The semitransparent black open circles mark points satisfying all imposed experimental constraints within \(3\sigma\), and the black dotted lines indicate the corresponding boundaries of the allowed region. The dark gray dashed lines in (b) and (c) indicate the boundaries of the region satisfying the \(95\) GeV \(\gamma\gamma\) signal strength constraint within \(2\sigma\). The orange and light purple bands indicate the \(1\sigma\) and \(2\sigma\) ranges of the observed 95 GeV signal strengths, respectively.}
\label{fig:signal-strength}
\end{figure}%
The \(W_R\) boson mediates coannihilation of \(\chi_i^0\chi_j^\pm\) and \(\chi^{\pm\pm}\chi_j^\mp\), with resonance enhancement occurring when the sum of the incoming fermion masses is close to \(m_{W_R}\). The \(Z'\) boson mediates annihilation and coannihilation of \(\chi_i^0\chi_j^0\), \(\chi_i^+\chi_j^-\), and \(\chi^{++}\chi^{--}\), with resonance enhancement occurring when the sum of the incoming fermion masses is close to \(m_{Z'}\). When the participating fermions are nearly degenerate with \(\chi_1^0\), the resonance conditions approximately reduce to \(2m_{\chi_1^0}\simeq m_{W_R}\) and \(2m_{\chi_1^0}\simeq m_{Z'}\), corresponding to the black and blue lines in Fig.~\ref{fig:scan-summary}(a), respectively. Near the resonances, the allowed dark matter masses increase with \(v_R\). This is because increasing \(v_R\) raises the masses of \(W_R\) and \(Z'\), shifting the corresponding resonances toward larger dark matter masses, as shown in Fig.~\ref{fig:scan-summary}(b). In addition to the resonance regions, the allowed points also lie in a low-mass nonresonant region, where the dark matter mass depends weakly on \(v_R\).


\begin{figure}[t]
\centering
\includegraphics[width=0.46\textwidth]{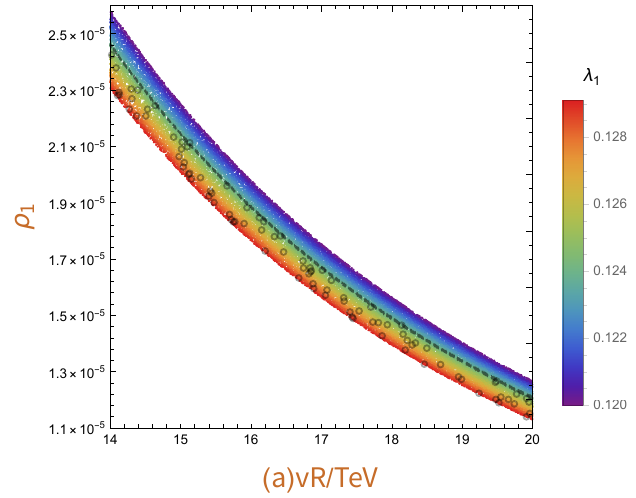}
\hspace{0.5cm}
\includegraphics[width=0.46\textwidth]{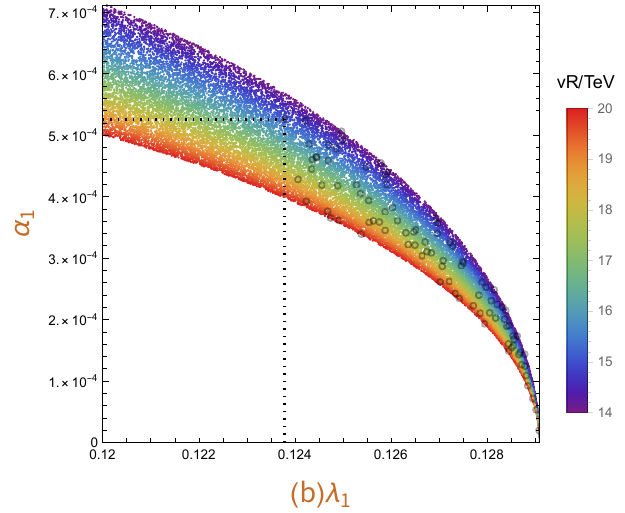}
\caption{Panel (a) shows \(\rho_1\) as a function of \(v_R\), with the color scale indicating \(\lambda_1\). Panel (b) shows \(\alpha_1\) as a function of \(\lambda_1\), with the color scale indicating \(v_R\). The semitransparent black open circles have the same meaning as in Fig.~\ref{fig:signal-strength}. The dotted lines indicate the boundaries of the region satisfying both the relic abundance and Higgs sector constraints within \(3\sigma\).}
\label{fig:alpha-rho}
\end{figure}

The dependence of the Higgs signal strengths on the model parameters is then examined over the same scanned parameter regions, with particular attention to compatibility with the dark matter relic abundance and direct detection constraints. The results are shown in Fig.~\ref{fig:signal-strength}, where semitransparent black open circles mark the parameter points satisfying both the Higgs signal strength and dark matter constraints. Figs.~\ref{fig:signal-strength}(a) and \ref{fig:signal-strength}(b) show that increasing \(\lambda_1\) reduces the \(95\) GeV \(b\bar b\) and \(\gamma\gamma\) signal strengths, respectively, while increasing the corresponding \(125\) GeV signal strengths. These trends are consistent with the approximate relations derived at the end of Sec.~III~C, and the dependence of the signal strengths on \(s_{95}^2\) is also reflected in Fig.~\ref{fig:signal-strength}(c). In the scanned parameter region, the \(95\) and \(125\) GeV Higgs signal strength constraints at \(3\sigma\) allow approximately \(0.1238\lesssim\lambda_1\lesssim0.129\). Further requiring the \(95\) GeV \(\gamma\gamma\) signal strength to lie within its \(2\sigma\) range narrows this interval to approximately \(0.1238\lesssim\lambda_1\lesssim0.1251\). This narrow interval reflects the tight constraints on \(\lambda_1\) from the \(95\) and \(125\) GeV signal strengths.


\begin{figure}[t]
\centering
\includegraphics[width=0.64\textwidth]{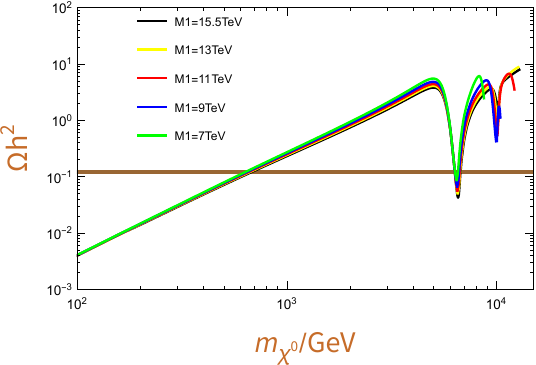}
\caption{Dark matter relic abundance as a function of \(m_{\chi_1^0}\) for different values of \(M_1\). The curves are obtained by varying \(M_{23}\) from \(0.1\) to \(13\) TeV, with \(v_R=17\) TeV, \(y=1\), and \(\tan\theta=1.25\). The brown band indicates the \(3\sigma\) range of the observed dark matter relic abundance.}
\label{fig:relic}
\end{figure}

Fig.~\ref{fig:alpha-rho} illustrates how \(\rho_1\) and \(\alpha_1\) are adjusted as \(v_R\) and \(\lambda_1\) vary to satisfy the Higgs mass constraints. Fig.~\ref{fig:alpha-rho}(a) shows that \(\rho_1\) decreases with increasing \(v_R\) at fixed \(\lambda_1\), and with increasing \(\lambda_1\) at fixed \(v_R\). Fig.~\ref{fig:alpha-rho}(b) shows that \(\alpha_1\) decreases with increasing \(\lambda_1\) at fixed \(v_R\), and with increasing \(v_R\) at fixed \(\lambda_1\). These trends are consistent with the approximate relations in Eqs.~\eqref{eq:light-scalar-rho1} and \eqref{eq:light-scalar-alpha1}. The allowed points show that both the relic abundance and Higgs signal strength constraints can be satisfied over a range of \(v_R\), with suitable values of \(\rho_1\) and \(\alpha_1\).

To clarify how individual parameters affect the dark matter observables, the relic abundance is calculated as a function of the relevant parameters, with the remaining parameters held fixed. Unless otherwise stated, the remaining parameters are fixed at the benchmark values given in Eq.~\eqref{eq:benchmark-parameters}, with the parameter variations specified in each figure.


\begin{figure}[t]
\centering
\includegraphics[width=0.46\textwidth]{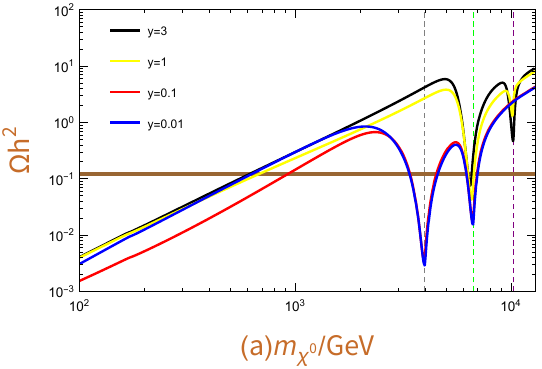}
\hspace{0.5cm}
\includegraphics[width=0.46\textwidth]{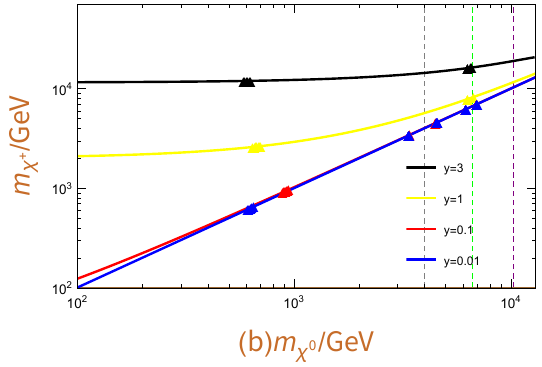}
\caption{Panel (a) shows the relic abundance versus \(m_{\chi_1^0}\) for different values of \(y\). Panel (b) shows the corresponding relation between \(m_{\chi_1^0}\) and \(m_{\chi_1^\pm}\). The curves are obtained by varying \(M_{23}\) from \(0.1\) to \(13\) TeV, with \(v_R=17\) TeV, \(\tan\theta=1.25\), and \(M_1=15.5\) TeV. In both panels, the gray, green, and purple vertical dashed lines indicate \(m_{W_R}/2\), \(m_{Z'}/2\), and \(m_{H^{\pm\pm}}/2\), from left to right. The brown band in (a) indicates the \(3\sigma\) range of the observed dark matter relic abundance. The triangles in (b) mark points satisfying both the relic abundance and Higgs constraints.}
\label{fig:combined}
\end{figure}

The dependence of the dark matter relic abundance on the parameter \(M_1\) is illustrated in Fig.~\ref{fig:relic}, with \(v_R=17\) TeV, \(y=1\), and \(\tan\theta=1.25\). For \(M_{23}<M_1\), the curves for different values of \(M_1\) lie close to one another in the regions consistent with the observed relic abundance, indicating that the relic abundance depends only weakly on \(M_1\) in these regions. For \(M_{23}>M_1\), \(\chi_1^0\) may be heavier than a charged fermion and therefore fail to serve as the dark matter candidate. These considerations support the choice \(M_1=15.5\) TeV used in all the random scan plots above, which ensures \(M_{23}<M_1\) throughout the scan range \(M_{23}\leq13\) TeV. Therefore, in the subsequent analysis, \(M_{23}\) is scanned from \(0.1\) to \(13\) TeV to vary the mass of the dark matter candidate, and \(M_1\) remains fixed at \(15.5\) TeV.

With \(v_R=17\) TeV, \(M_1=15.5\) TeV, and \(\tan\theta=1.25\), Fig.~\ref{fig:combined} compares the results for \(y=3,\ 1,\ 0.1,\) and \(0.01\). Panels (a) and (b) show the dark matter relic abundance and the mass of \(\chi_1^\pm\), respectively, as functions of \(m_{\chi_1^0}\). The three dips in Fig.~\ref{fig:combined}(a) arise from the \(W_R\), \(Z'\), and \(H^{\pm\pm}\) resonances. For larger \(y\), the large mass splitting between \(\chi_1^0\) and \(\chi_1^\pm\) shown in Fig.~\ref{fig:combined}(b) reduces the thermal abundance of \(\chi_1^\pm\) during freeze-out, thereby suppressing coannihilation through \(W_R\) exchange. Therefore, the \(W_R\) resonance dip is absent for larger values of \(y\). %
\begin{figure}[t]
\centering
\includegraphics[width=0.46\textwidth]{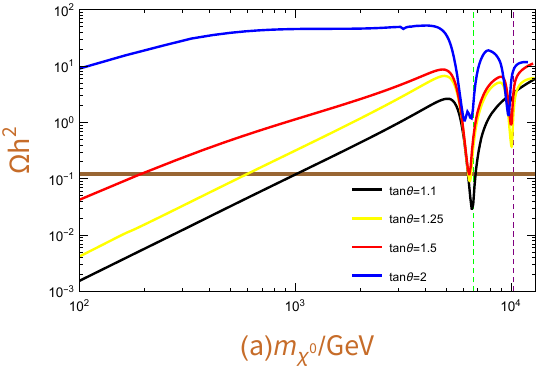}
\hspace{0.5cm}
\includegraphics[width=0.46\textwidth]{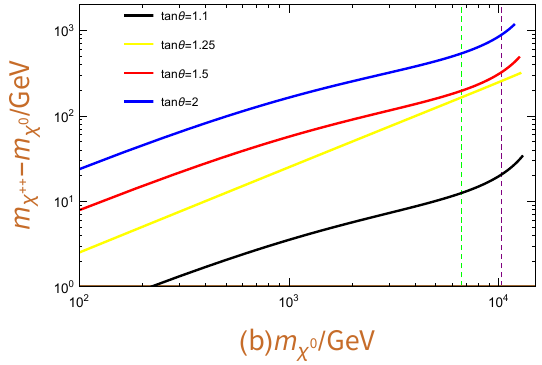}
\caption{Panel (a) shows the relic abundance versus \(m_{\chi_1^0}\) for different values of \(\tan\theta\). Panel (b) shows the corresponding mass splitting \(m_{\chi^{\pm\pm}}-m_{\chi_1^0}\) versus \(m_{\chi_1^0}\). The curves are obtained by varying \(M_{23}\) from \(0.1\) to \(13\) TeV, with \(v_R=17\) TeV, \(M_1=15.5\) TeV, and \(y=1\). In both panels, the green and purple vertical dashed lines indicate \(m_{Z'}/2\) and \(m_{H^{\pm\pm}}/2\), from left to right. The brown band in (a) indicates the \(3\sigma\) range of the observed dark matter relic abundance.}
\label{fig:tanbeta}
\end{figure}%
For smaller \(y\), the \(H^{\pm\pm}\) resonance dip is barely visible. This is because the couplings of \(H^{\pm\pm}\) to \(\chi_i^\pm\chi_j^\pm\) and \(\chi_i^0\chi^{\pm\pm}\) are proportional to the triplet Yukawa couplings \(\lambda_{1,2}^T\) and therefore become weaker as \(y\) decreases. Fig.~\ref{fig:combined}(b) shows that \(m_{\chi_1^\pm}\) is at least several hundred GeV when the relic abundance constraint is satisfied. In the parameter region considered here, the charged-fermion loop contribution to \(h_{95}\to\gamma\gamma\) is small and therefore has only a minor effect on the corresponding diphoton signal strength. With the Higgs sector parameters fixed at the values given above, the Higgs constraints are assumed to remain satisfied in the subsequent analysis of these fermion sector parameters.

Fig.~\ref{fig:tanbeta}(a) shows that the relic abundance increases with \(\tan\theta\). To better illustrate this dependence, \(y\) is set to \(1\), with \(v_R=17\) TeV and \(M_1=15.5\) TeV. For sufficiently large \(y\), decreasing \(\tan\theta\) can shift the dark matter mass at which the observed relic abundance is reproduced in the nonresonant region. %
\begin{figure}[t]
\centering
\includegraphics[width=0.38\textwidth]{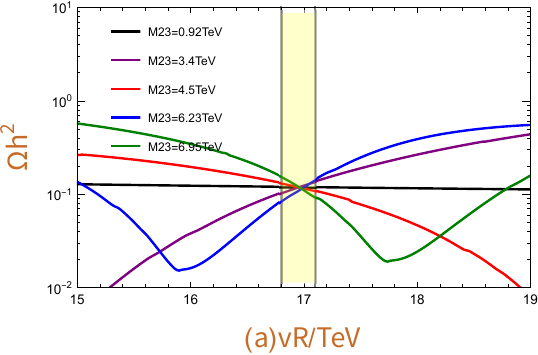}
\hspace{0.5cm}
\includegraphics[width=0.38\textwidth]{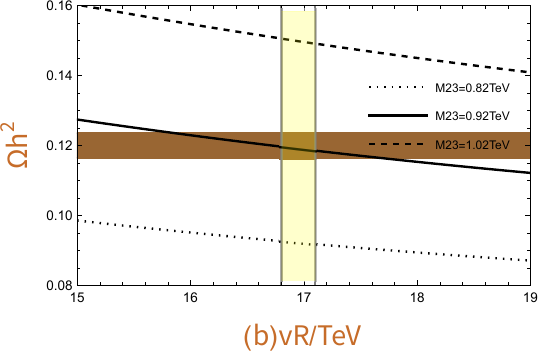}\\[1ex]
\includegraphics[width=0.38\textwidth]{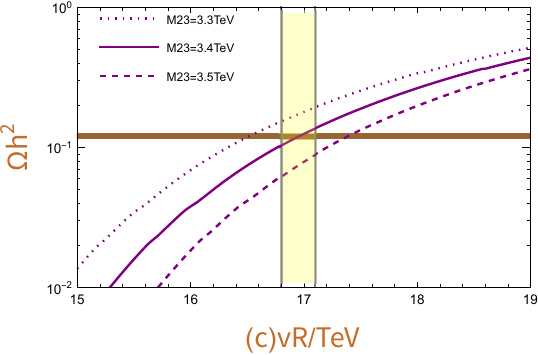}
\hspace{0.5cm}
\includegraphics[width=0.38\textwidth]{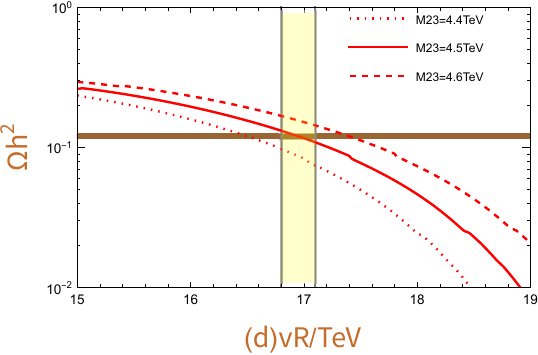}\\[1ex]
\includegraphics[width=0.38\textwidth]{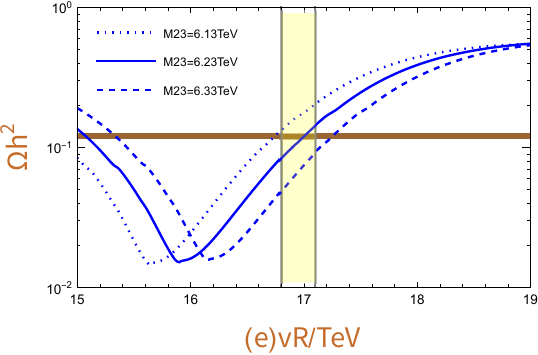}
\hspace{0.5cm}
\includegraphics[width=0.38\textwidth]{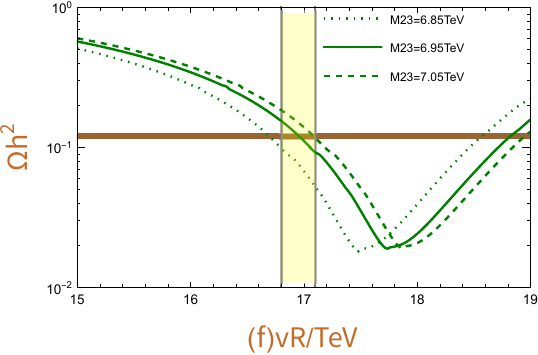}
\caption{Panel (a) shows the relic abundance as a function of \(v_R\) for five values of \(M_{23}\). Panels (b)--(f) correspond to these five values in order, with \(M_{23}\) varied by \(\pm0.1\) TeV around each value. In all panels, \(v_R\) is varied from \(15\) to \(19\) TeV, with \(M_1=15.5\) TeV, \(y=0.1\), and \(\tan\theta=1.25\). The brown bands indicate the \(3\sigma\) range of the observed dark matter relic abundance, while the yellow bands indicate the \(v_R\) range satisfying the Higgs mass and signal strength constraints.}
\label{fig:vr-scan}
\end{figure}%
Increasing \(\tan\theta\) leads to a larger mass splitting between \(\chi^{\pm\pm}\) and \(\chi_1^0\), as shown in Fig.~\ref{fig:tanbeta}(b), thereby suppressing coannihilation involving \(\chi^{\pm\pm}\). Combining the results in Figs.~\ref{fig:combined} and \ref{fig:tanbeta} shows that reproducing the observed relic abundance through the \(H^{\pm\pm}\) resonance is difficult, supporting the focus on the \(W_R\) and \(Z'\) resonance regions. We therefore focus primarily on the region with \(y=0.1\) and \(\tan\theta=1.25\).

With \(M_1=15.5\) TeV, \(y=0.1\), and \(\tan\theta=1.25\), Fig.~\ref{fig:vr-scan} shows the dependence of the relic abundance on \(v_R\) for different values of \(M_{23}\), with all other Higgs sector parameters held fixed. At \(v_R=17\) TeV, this setup corresponds to the \(y=0.1\) case shown in Fig.~\ref{fig:combined}(a). Representative values of \(M_{23}\) are selected near the points on that curve that reproduce the observed relic abundance, and \(v_R\) is then varied around \(17\) TeV to examine how the relic abundance changes. For the five values \(M_{23}=0.92,\ 3.4,\ 4.5,\ 6.23,\) and \(6.95\) TeV shown in Fig.~\ref{fig:vr-scan}(a), the relic abundance and Higgs constraints can be satisfied simultaneously for suitable values of \(v_R\). Figs.~\ref{fig:vr-scan}(b)--\ref{fig:vr-scan}(f) correspond to these five \(M_{23}\) values in order, with each panel showing the results for the central value and two nearby values shifted by \(\pm0.1\) TeV. In Fig.~\ref{fig:vr-scan}(b), the relic abundance depends only weakly on \(v_R\). This region is far from the \(W_R\) and \(Z'\) resonances, so changes in their masses as \(v_R\) varies have little effect on the relic abundance. In Figs.~\ref{fig:vr-scan}(c) and \ref{fig:vr-scan}(d), the relic abundance increases and decreases with \(v_R\), respectively. Increasing \(v_R\) raises \(m_{W_R}\), moving the system away from resonance in Fig.~\ref{fig:vr-scan}(c) and toward resonance in Fig.~\ref{fig:vr-scan}(d). Figs.~\ref{fig:vr-scan}(e) and \ref{fig:vr-scan}(f) show behavior similar to that near the \(W_R\) resonance, with the relic abundance decreasing when the system moves toward the \(Z'\) resonance and increasing when it moves away. These results show that, for suitable values of \(M_{23}\), the observed relic abundance can be reproduced within the range of \(v_R\) allowed by the Higgs constraints.

\Needspace{4\baselineskip}
\section{Conclusion}

We have investigated dark matter, and the Higgs bosons' masses and signal strengths in an LRSM extended by three \(SU(2)_R\) triplet Weyl fermions. The lightest neutral fermion \(\chi_1^0\) serves as the dark matter candidate, while \(h_1\), chosen as the 95 GeV scalar, can accommodate the \(\gamma\gamma\) and \(b\bar b\) excesses. In the same parameter regions, \(h_2\) is consistent with the measured mass and signal strengths of the \(125\) GeV Higgs boson.

The observed dark matter relic abundance can be reproduced in a low-mass nonresonant region and near the \(W_R\) and \(Z'\) resonances. Increasing \(v_R\) raises the masses of \(W_R\) and \(Z'\) and shifts the resonance regions toward larger dark matter masses. When the observed relic abundance is reproduced near the \(W_R\) or \(Z'\) resonance, the dark matter mass constrains the mass of the corresponding gauge boson, and vice versa. The calculated spin-independent scattering cross sections lie well below the experimental limits, so no parameter point shown in the direct detection analysis is excluded.

Scalar mixing allows the 95 GeV excesses to be accommodated while satisfying the 125 GeV Higgs constraints. With the two light scalar masses constrained near 95 and 125 GeV, increasing \(\lambda_1\) reduces the 95 GeV signal strengths and increases the corresponding 125 GeV signal strengths in the parameter region studied. The VEV \(v_R\) enters both the masses of \(W_R\) and \(Z'\) and the CP-even Higgs mass matrix, connecting the dark matter and Higgs observables. Our numerical analysis identifies parameter regions that simultaneously reproduce the observed relic abundance, satisfy direct detection bounds, and accommodate the 95 GeV excesses consistently with the 125 GeV Higgs constraints.

\Needspace{4\baselineskip}
\noindent{\bf Acknowledgments}\par
This work is supported by the Major Project of National Natural Science Foundation of China (NNSFC) (No. 12235008), the National Natural Science Foundation of China (NNSFC) (No. 12075074, No. 12075073), the Natural Science Foundation of Hebei province(No.A2022201022, No. A2023201041, No. 1267051167), the Natural Science Foundation of Hebei Education Department(No. QN2022173), the Project of the China Scholarship Council (CSC) (No. 202408130113). This work is also supported by Funda\c{c}\~{a}o para a Ci\^{e}ncia e a Tecnologia (FCT, Portugal) through the projects UID/00777/2025 (https://doi.org/10.54499/UID/00777/2025).

\Needspace{4\baselineskip}

\end{document}